%% file: main.tex
\documentclass[utf8]{firefly}
\setcitestyle{square}

\usepackage{url,hyperref,microtype,subcaption,multirow,booktabs}
\usepackage[letterpaper,margin=1in,headheight=20pt,headsep=10pt,footskip=30pt]{geometry}
\usepackage{setspace}
\usepackage{placeins}
\def\keyFont{\fontsize{8}{11}\helveticabold }
\def\firstAuthorLast{Chung and Karagiorgi}
\def\Authors{Seokju Chung\,$^{1,*}$ and Georgia Karagiorgi\,$^{1}$}
\def\Address{$^{1}$Department of Physics, Columbia University, New York, NY, United States}
\def\corrAuthor{Seokju Chung}
\def\corrEmail{sc5303@nevis.columbia.edu}

\begin{document}
\onecolumn
\firstpage{1}

\title[Real-Time Anomaly Detection for Neutrino Detectors]{FIREFLY: An End-to-End Framework for Benchmarking Real-time Anomaly Detection in Particle Imaging Detectors and Example Application on LArTPC Open Data}

\author[\firstAuthorLast ]{\Authors}
\address{}
\correspondance{}
\extraAuth{}

\maketitle

\begin{abstract}
\section{}
Next-generation imaging detectors in particle and astroparticle physics, such as liquid argon time projection chambers, will record data at rates far beyond what can be stored and processed offline, so data must be selected in real time without losing rare signals that may be poorly modeled or not anticipated. We present FIREFLY, an end-to-end framework for developing and benchmarking real-time anomaly detection on particle-imaging detector data, from training to inference on a field-programmable gate array (FPGA). The pipeline has two parts. In the first, which is specific to the detector and the task, a large network (the Teacher) is trained on detector images to produce an anomaly score. In the second, which is largely independent of the application, the Teacher is compressed by knowledge distillation into a small quantized convolutional network (the Student), which is converted to firmware with hls4ml, deployed on an FPGA, and benchmarked for task performance, resource usage, latency, and power. As an example application, we train a convolutional autoencoder on cosmogenic backgrounds in public MicroBooNE data, with a small sample of simulated electron-neutrino interactions as outlier exposure, and distill it into two Students with 17 and 37 times fewer parameters, deployed on a Xilinx Alveo U250 card. At a background acceptance of 1\%, the Students select about three times as many electron-neutrino interactions as a selection based on the integrated pixel intensity, match the Teacher performance, and agree closely between firmware and software implementations. Each occupies less than a fifth of one super logic region on the FPGA and processes a 64$\times$64 image in under 50~\textmu s. Signals that resemble the training background, such as muon-neutrino interactions, are only weakly separated. We discuss what is needed for deployment in running and future experiments.

\tiny
\keyFont{\section{Keywords:} anomaly detection, liquid argon time projection chamber, neutrino detector, real-time trigger, knowledge distillation, FPGA, hls4ml, autoencoder}
\end{abstract}

\input{sections/introduction}

\input{sections/methods}

\input{sections/results}

\input{sections/discussion}

\FloatBarrier
\input{sections/appendix}

\section*{Conflict of Interest Statement}
The authors declare that the research was conducted in the absence of any commercial or financial relationships that could be construed as a potential conflict of interest.

\section*{Author Contributions}
SC: Conceptualization, Methodology, Software, Formal analysis, Investigation, Visualization, Writing - original draft. GK: Conceptualization, Supervision, Funding acquisition, Writing - review \& editing.

\section*{Funding}
This work was supported by the National Science Foundation under award OAC-2209917.

\section*{Acknowledgments}
The authors acknowledge the MicroBooNE Collaboration for making publicly available the data sets [10.5281/zenodo.7262009, 10.5281/zenodo.7262140] employed in this work. These data sets consist of simulated neutrino interactions from the Booster Neutrino Beamline overlaid on top of cosmic data collected with the MicroBooNE detector [2017 JINST 12 P02017]. SC thanks Akshay Malige (Brookhaven National Laboratory) and Jack Cleeve (Columbia University) for helpful discussions on FPGAs.

\section*{Generative AI Statement}
The authors declare that generative AI was used in the preparation of this manuscript. Claude Opus 5.5 (Anthropic, accessed through Claude Code) assisted with copy-editing, conversion to the journal template, and preparation of analysis and plotting scripts. All scientific content, analyses and numerical results were produced and verified by the authors, who take full responsibility for the manuscript.

\section*{Data Availability Statement}
The MicroBooNE open data sets analyzed in this study are available on Zenodo at \url{https://doi.org/10.5281/zenodo.7262009} (inclusive BNB sample) and \url{https://doi.org/10.5281/zenodo.7262140} (electron-neutrino sample). The code used for preprocessing, training, firmware generation and the figures in this article is available at \url{https://github.com/NevisRAD/E2E4RAD}. An implementation of the pipeline described in Appendix~\ref{app:pipeline}, with a guide to each stage and a small example that runs on toy images, is available at \url{https://github.com/NevisRAD/FIREFLY}. 

\bibliographystyle{firefly}
\bibliography{biblio}

\end{document}

%% file: sections/introduction.tex
\section{Introduction}
\label{sec:introduction}
Liquid argon time projection chambers (LArTPCs)~\cite{Rubbia:1977zz} record ionization charge produced by charged particles traversing a uniform liquid argon volume as images with millimeter-scale resolution. LArTPCs are the technology of choice for past, current, and future accelerator-based neutrino experiments, including MicroBooNE~\cite{acciarri_design_2017}, the Short-Baseline Neutrino (SBN) Program~\cite{MicroBooNE:2015bmn}, and the Deep Underground Neutrino Experiment (DUNE)~\cite{Abi_2020}. The same technology is also being developed for space-based particle imaging applications such as GRAMS~\cite{ARAMAKI2020107} and GammaTPC~\cite{Shutt:2025xvc}. These detectors are designed to be read out continuously with high resolution, and thus produce data volumes far exceeding what can be readily stored or transferred for offline processing. The problem is particularly acute for DUNE, which will operate for more than a decade and search for rare, non-accelerator neutrino signals such as supernova neutrino bursts and proton decay. Such searches require data selection that is efficient and runs in real time with low latency and/or high throughput~\cite{bartoldus2022innovationstriggerdataacquisition}. Space-based instruments face the same problem under much tighter limits on power, mass, and telemetry. Real-time selection is harder still when the signals of interest are not precisely known or not well modeled, because a selection designed for one signal hypothesis may reject signals it did not anticipate.

Anomaly detection addresses this problem by learning what nominal detector activity looks like and flagging anything that departs from it, without relying on a specific signal model. An autoencoder trained only on background images reconstructs them well. An image whose features are absent from the training sample is reconstructed poorly, and its reconstruction error can serve as an anomaly score. In this work, we train such an autoencoder on real LArTPC data containing cosmic-ray backgrounds and additionally apply outlier exposure (OE)~\cite{Hendrycks:2019oe,pol2023kd}: during training, a small labeled sample of out-of-distribution images is shown to the network, which is penalized if it reconstructs them too well. OE sharpens the boundary between nominal and anomalous inputs while leaving the score defined by reconstruction quality, so images that differ from the background can still be flagged even when they do not resemble the OE sample. We use simulated charged-current electron-neutrino ($\nu_e$ CC) interactions as the OE sample and as the primary benchmark signal.

A major obstacle to real-time deployment is that accurate autoencoders are too large for the resource-limited hardware typically used in trigger systems. Following Pol et al.~\cite{pol2023kd}, we use knowledge distillation~\cite{hinton2015distillingknowledgeneuralnetwork} to compress a high-capacity autoencoder (the Teacher) into a small convolutional network (the Student) that regresses the Teacher's anomaly score directly from the input image, without reconstructing it. Two Students of different size are studied; each is trained with quantization-aware training in QKeras~\cite{Coelho:2021qkeras}, converted to high-level synthesis (HLS) code with \texttt{hls4ml}~\cite{fastml_hls4ml,Duarte:2018ite,Aarrestad:2021zos,Ghielmetti:2022ndm,Schulte:2025mai}, and deployed on a field-programmable gate array (FPGA), specifically a Xilinx Alveo U250 accelerator card~\cite{AMDUG1289}.

This work builds on several earlier studies. Our previous work~\cite{chung2025realtimeanomalydetectionliquid} demonstrated autoencoder-based anomaly detection for LArTPCs in a fully unsupervised setting. An autoencoder trained on a mixture of real cosmic-ray data and overlaid simulated beam-neutrino interactions distinguished interactions with multiple tracks, but the distilled Student remained too large for practical FPGA deployment. A study within DUNE~\cite{Novello:2025} trained an autoencoder on simulated radiological backgrounds in the far-detector collection plane and evaluated it on supernova neutrino interactions (elastic scattering and charged current); its anomaly score separated signal from background better than a simpler traditional selection based on summed analog-to-digital converter (ADC) counts. The same knowledge-distillation strategy is used by the Calorimeter Image Convolutional Anomaly Detection Algorithm (CICADA)~\cite{CMS-DP-2024-121,gerlach2025evaluationnovelfastmachine}, which runs in the Level-1 calorimeter trigger of the CMS experiment. Finally, the SparsePixels framework~\cite{tsoi2025sparsepixelsefficientconvolutionsparse} showed that sparse convolutional neural networks on FPGAs can further reduce resource utilization and latency for sparse images such as LArTPC data. Sparse convolutions are not used in the present work, but they are a promising future direction.

We call the presented framework FIREFLY (Fast Inference for Rare Events based on Features in Liquid-argon ionization imagerY). Like CICADA, FIREFLY targets fast inference on FPGAs, but it accommodates the much larger input images typical of LArTPC data. The main contributions of this work are: (i) a complete, reproducible workflow from public detector data to an FPGA bitstream, with each stage benchmarked for hardware resources, latency, and power; (ii) an anomaly detector trained on real LArTPC data containing cosmic-ray background with outlier exposure and evaluated on held-out simulated neutrino interactions; and (iii) a quantitative assessment of what is lost at each compression step, from Teacher to Student to fixed-point firmware.

The remainder of this paper is organized as follows. Section~\ref{sec:methods} gives an overview of the pipeline and describes the data, the models, their training, the FPGA implementation, and the evaluation procedure; the stages of the pipeline are described in general terms in Appendix~\ref{app:pipeline}. Section~\ref{sec:results} presents the anomaly detection performance and the hardware resource utilization, latency, and power. Section~\ref{sec:discussion} discusses the results, their limitations, and the steps needed for deployment in current and future LArTPC experiments.

%% file: sections/methods.tex
\section{Materials and Methods}
\label{sec:methods}

\subsection{Overview of the pipeline}
\label{sec:pipeline}
\begin{figure}[!htbp]
    \centering
    \includegraphics[width=\textwidth]{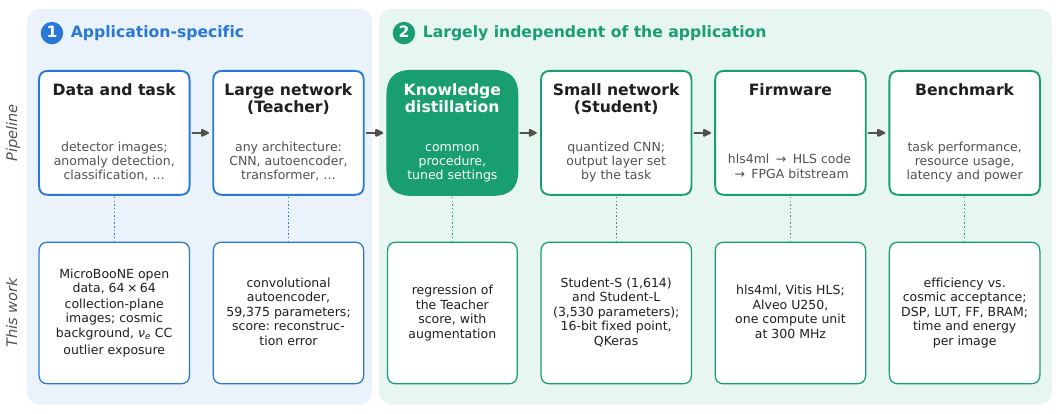}
    \caption{The FIREFLY pipeline. The stages in part~1 are specific to the detector and the task; the stages in part~2 are largely independent of the application. The upper row shows each stage in general form, and the lower row its implementation in this work. The stages are described in Appendix~\ref{app:pipeline}.}
    \label{fig:pipeline}
\end{figure}

FIREFLY is organized as a sequence of stages, shown in Figure~\ref{fig:pipeline}, that fall into two parts. The first part is specific to the application: the detector data and the task determine how the images are prepared and which large network, the Teacher, is trained on them. The Teacher is not constrained by the target hardware and can have any architecture suited to the data. The second part is largely independent of the application: the Teacher is compressed by knowledge distillation into a small, quantized convolutional network, the Student, which is converted to firmware with \texttt{hls4ml} and implemented on an FPGA. Each stage is then benchmarked for task performance, resource usage, latency, and power. The remainder of this section describes the implementation used in this work, in the order of the pipeline. Appendix~\ref{app:pipeline} describes each stage in general terms, together with what has to be adapted for a new application.

\subsection{Data sets}
\label{sec:data}
We use the publicly available MicroBooNE open data sets~\cite{Cerati:2023} that include wire-level information~\cite{MicroBooNE:InclusiveWire,MicroBooNE:NueWire}. Each event consists of cosmic-ray activity recorded with the MicroBooNE detector~\cite{acciarri_design_2017}, on which a simulated interaction of a neutrino from the Booster Neutrino Beam (BNB) is overlaid. The first sample (inclusive BNB) contains all neutrino flavors and interaction types, with interaction vertices throughout the cryostat and relative abundances following the nominal flux and cross-section models (dominated by muon neutrino interactions at $>99$\%). The second sample contains only $\nu_e$ CC interactions with vertices inside the active volume of the time projection chamber. The background in both samples is therefore real detector data, while the neutrino interactions are simulated.

The wire waveforms in the open data sets have already been noise-filtered and deconvolved, and regions of interest have been identified. We use only the collection plane, which consists of 3456 wires with a 3~mm pitch. Each event is read out over 6400 time ticks of 0.5~\textmu s (3.2~ms), giving a two-dimensional image of 6400$\times$3456 ADC values.
\subsection{Preprocessing}
\label{sec:preprocessing}
\begin{figure}[!tbp]
    \centering
    \includegraphics[width=\textwidth]{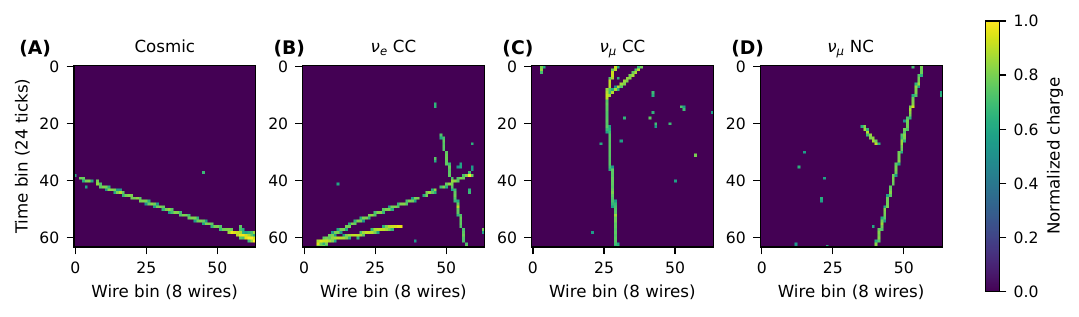}
    \caption{Examples of normalized $64\times64$ input images after preprocessing: \textbf{(A)} cosmic-ray background, \textbf{(B)} $\nu_e$ CC interaction, \textbf{(C)} $\nu_\mu$ CC interaction, \textbf{(D)} $\nu_\mu$ NC interaction. Each pixel sums 24 time ticks (12~\textmu s) and 8 collection wires (24~mm). The neutrino images also contain overlaid cosmic-ray activity.}
    \label{fig:inputs}
\end{figure}

The image-preparation steps are summarized below; example inputs are shown in Figure~\ref{fig:inputs}.

\begin{enumerate}
    \item \textbf{Time downsampling.} Groups of six consecutive time ticks are summed, giving 1066 time bins (3~\textmu s each) per wire.
    \item \textbf{Truth labeling.} Labels are derived from the reconstructed hits provided in the data sets. A hit is a Gaussian pulse fitted to the waveform of a single wire; its hit time $t_\mathrm{hit}$ is the peak time of the Gaussian, and its RMS width $\sigma_\mathrm{hit}$ is the standard deviation of the Gaussian. Each hit covers the pixels on its wire within $t_\mathrm{hit}\pm2\sigma_\mathrm{hit}$. A hit with simulated energy deposits is matched to the simulated particle that contributed the largest fraction of its energy, and the pixels it covers are labeled as neutrino activity. A hit without simulated energy deposits originates from the recorded cosmic-ray data, and the pixels it covers are labeled as cosmic activity.
    \item \textbf{Windowing.} In each event, a window of 256 time bins $\times$ 512 wires (0.768~ms of drift time $\times$ 1.54~m) is placed to contain the largest possible number of neutrino-labeled pixels. This window is the signal image. Up to five further, non-overlapping windows of the same size that contain no neutrino-labeled pixels are sampled at random from the same event and used as cosmic-background images. If fewer than five such windows exist, the remaining ones are chosen to minimize neutrino-labeled pixels. Cosmic-background images are taken from both samples; signal images from the inclusive and $\nu_e$ samples form the BNB and $\nu_e$ CC data sets, respectively.
    \item \textbf{Pooling.} Each window is sum-pooled by a factor of 4 in time and 8 in wire to $64\times64$ pixels. Each pixel corresponds to 24 ticks (12~\textmu s) and 8 wires (24~mm), and pooled pixels with fewer than 50 ADC counts are set to zero to suppress residual noise.
    \item \textbf{Activity filter.} Images with fewer than 50 non-zero pixels are discarded from all samples.
    \item \textbf{Normalization.} Pixel values $q$ are transformed as $x=\min\!\left[\ln(1+q)/q_{99},\,1\right]$, where $q_{99}$ is the 99th percentile of $\ln(1+q)$ over non-zero pixels in the training images. The logarithm compresses the large dynamic range between minimum-ionizing tracks and dense charge deposits; normalized inputs were also found to perform better in the DUNE study~\cite{Novello:2025}.
\end{enumerate}

After the activity filter, 81{,}789 cosmic-background images remain. They are split randomly into training (68\%), validation (12\%), and test (20\%) sets of 55{,}616, 9{,}815, and 16{,}358 images. Of the 18{,}903 $\nu_e$ CC images, a random half (9{,}451 images) is used for OE during training and the other half (9{,}452 images) is held out for evaluation. For the Student training (Section~\ref{sec:training}), 15\% of the OE half (1{,}418 images) is set aside as an OE validation set, leaving 8{,}033 OE training images. All 15{,}752 BNB images are used only for evaluation. They are divided by the simulated interaction into a set of 12{,}305 charged-current muon neutrino ($\nu_\mu$ CC) images and a set of 3{,}351 neutral-current muon neutrino ($\nu_\mu$ NC) images, with antineutrinos grouped with neutrinos of the same flavor; the remaining 96 $\nu_e$ interactions (81 CC and 15 NC) are too few for a separate evaluation and are not used. Every result in Section~\ref{sec:results} is obtained on the cosmic test set, the held-out $\nu_e$ CC set, and the $\nu_\mu$ CC and $\nu_\mu$ NC sets.

The cosmic-background images serve as the nominal class. Since both cosmic rays and $\nu_\mu$ CC interactions, which make up most of the BNB sample, contain muon-like tracks, $\nu_e$ CC interactions, which produce electromagnetic showers, are used as the primary anomaly benchmark, as in the SparsePixels study~\cite{tsoi2025sparsepixelsefficientconvolutionsparse}. Evaluation on $\nu_\mu$ CC interactions indicates how the method responds to signals that are topologically similar to the background. Evaluation on $\nu_\mu$ NC interactions, which produce hadronic activity and $\pi^0$ decay electromagnetic showers but no muon, indicates how the method responds to a topology that is absent from both the training background and the OE sample.

\subsection{Teacher and Student networks}
\label{sec:networks}
The layer structures of both networks are listed in Table~\ref{tab:architecture}. The Teacher is a convolutional autoencoder with 59{,}375 parameters. Its encoder consists of four convolution and average-pooling stages that reduce the 64$\times$64 input to a 4$\times$4$\times$40 feature map, followed by a convolutional bottleneck that compresses it to 4$\times$4$\times$4 (64 values). The decoder mirrors the encoder with four transposed convolutions and returns an image of the same size as the input. The Teacher anomaly score is the reconstruction mean squared error (MSE) over the non-zero pixels of the input image $x$:
\begin{equation}
    s_\mathrm{T}(x) = \frac{1}{|P(x)|}\sum_{p\in P(x)} \left(x_p - \hat{x}_p\right)^2, \qquad P(x)=\{p : x_p>0\},
    \label{eq:teacherScore}
\end{equation}
where $\hat{x}$ is the reconstructed image. Restricting the sum to non-zero pixels prevents the score of these sparse images, in which the median fraction of non-zero pixels is 2\% for cosmic and 5\% for $\nu_e$ CC images, from being dominated by the empty background.
We study two Students of different width, Student-S (1{,}614 parameters) and Student-L (3{,}530 parameters), which share one topology (Table~\ref{tab:architecture}). Each consists of four quantized 3$\times$3 convolutions with stride 1, each followed by 2$\times$2 average pooling, which reduce the image from 64$\times$64 to 4$\times$4 pixels; global average and global max pooling, whose outputs are concatenated; and two dense layers that produce a single non-negative output. Student-L has 1.5 times as many filters and dense units as Student-S. Because the first convolution operates at the full input resolution, the Students can resolve the fine track and shower structure that distinguishes the event topologies before the image is downsampled. In the streaming FPGA implementation, the throughput is set by the rate at which input pixels arrive (about three clock cycles per pixel), and the number of multipliers scales with the number of weights rather than with the image size, so processing the full resolution costs few additional resources (Section~\ref{sec:fpga}). Convolution weights and activations are quantized to 16-bit fixed point with six integer bits through quantization-aware training in QKeras~\cite{Coelho:2021qkeras}. The first dense layer includes batch normalization, which is folded into its weights; its weights and biases are also quantized to 16 bits with six integer bits, so that the folded weights are not clipped.

\begin{table}[!htbp]
    \centering
    \caption{Layer structure of the Teacher and Student networks. Conv: two-dimensional convolution; AvgPool: $2\times2$ average pooling; ConvT: transposed convolution with stride 2; GAP/GMP: global average/max pooling. All hidden layers use ReLU activations; the Teacher and Student outputs also pass through a ReLU. Student convolutions use $3\times3$ kernels with stride 1 and `same' padding and have no bias terms; batch normalization in the first Student dense layer is folded into its weights. Where two values are given, they refer to Student-S / Student-L.}
    \label{tab:architecture}
    \begin{tabular}{lll}
        \toprule
        Network & Layer & Output shape \\
        \midrule
        \multirow{9}{*}{\shortstack[l]{Teacher\\(59{,}375 parameters)}}
          & Conv $3\times3$, 20 filters + AvgPool & $32\times32\times20$ \\
          & Conv $3\times3$, 30 filters + AvgPool & $16\times16\times30$ \\
          & Conv $3\times3$, 40 filters + AvgPool & $8\times8\times40$ \\
          & Conv $3\times3$, 40 filters + AvgPool & $4\times4\times40$ \\
          & Conv $3\times3$, 4 filters (bottleneck) & $4\times4\times4$ \\
          & ConvT $3\times3$, 40 filters & $8\times8\times40$ \\
          & ConvT $3\times3$, 40 filters & $16\times16\times40$ \\
          & ConvT $3\times3$, 30 filters & $32\times32\times30$ \\
          & ConvT $3\times3$, 1 filter & $64\times64\times1$ \\
        \midrule
        \multirow{7}{*}{\shortstack[l]{Student-S / Student-L\\(1{,}614 / 3{,}530 parameters)}}
          & QConv $3\times3$, 4 / 6 filters + AvgPool & $32\times32\times(4/6)$ \\
          & QConv $3\times3$, 6 / 9 filters + AvgPool & $16\times16\times(6/9)$ \\
          & QConv $3\times3$, 8 / 12 filters + AvgPool & $8\times8\times(8/12)$ \\
          & QConv $3\times3$, 8 / 12 filters + AvgPool & $4\times4\times(8/12)$ \\
          & GAP and GMP, concatenated & 16 / 24 \\
          & QDense, 16 / 24 units & 16 / 24 \\
          & Dense, 1 unit & 1 \\
        \bottomrule
    \end{tabular}
\end{table}

\subsection{Training with outlier exposure and knowledge distillation}
\label{sec:training}
The Teacher is trained to minimize
\begin{equation}
    \mathcal{L}_\mathrm{T} = \big\langle s_\mathrm{T}(x)\big\rangle_{x\in\mathcal{B}_\mathrm{cosmic}} + \lambda\,\big\langle \max\left[0,\; m - s_\mathrm{T}(x')\right]\big\rangle_{x'\in\mathcal{B}_\mathrm{OE}},
    \label{eq:teacherLoss}
\end{equation}
where each training step uses a batch $\mathcal{B}_\mathrm{cosmic}$ of 512 cosmic images and a batch $\mathcal{B}_\mathrm{OE}$ of 128 OE images, $\lambda=0.5$, and $m=0.05$. The second term penalizes the Teacher whenever it reconstructs an OE image with an error below the margin $m$, and vanishes once the error exceeds it.

The Teacher is trained jointly with a smaller auxiliary Student, whose first two convolutions use strides of 4 and 2, in a co-learning scheme following CICADA~\cite{gerlach2025evaluationnovelfastmachine}. In each outer epoch, (i)~the Teacher is trained for one epoch with Equation~\ref{eq:teacherLoss}; (ii)~the Teacher weights with the lowest cosmic validation loss so far are reloaded; (iii)~the Student targets are recomputed with these weights; and (iv)~the Student is trained for ten epochs on the updated targets. The Teacher uses the Adam optimizer with a learning rate of $10^{-3}$. Training stops when the Teacher validation loss has not improved for 15 outer epochs, and the Teacher checkpoint with the lowest validation loss is retained. This Teacher is used, unchanged, for all results in this paper.

The Students are then distilled from the final, frozen Teacher. Each Student is trained to regress the Teacher score in logarithmic form, $y = \ln\left[1 + 100\, s_\mathrm{T}(x)\right]$, which compresses the long tail of the Teacher score distribution. Each batch of 1024 images contains 75\% cosmic training images and 25\% OE training images, so that the Student also learns the Teacher response to anomalous inputs. The loss is the mean absolute error weighted by $(y/\langle y\rangle)^{1/2}$, where $\langle y\rangle$ is the mean target over the training set, which gives more weight to the high-score tail that sets the selection. To cover more of the input space than the training images alone, each batch is augmented on the fly: every image is flipped along the wire and time axes with a probability of 0.5 each, and with a probability of 0.3 it is overlaid with another image of the batch by summing the two in raw ADC units and renormalizing, which mimics pile-up of independent activity. The Teacher is evaluated on the augmented images to provide their targets, so that the Student is trained to match the Teacher function rather than a fixed set of labels~\cite{beyer2022knowledge}. Training uses the Adam optimizer for 600 epochs, with a learning rate that starts at $3\times10^{-3}$ and decays to 1\% of this value along a cosine schedule. After each epoch, the Spearman rank correlation~\cite{spearman1904proof} between Student output and Teacher target is computed on the cosmic validation set and on the OE validation set, and the checkpoint with the highest mean of the two is retained; the rank correlation is used because a selection threshold depends only on the ordering of the scores. Training takes 23~min (Student-S) and 40~min (Student-L) on one GPU.

\subsection{FPGA implementation}
\label{sec:fpga}
The trained Students are converted to C++ HLS code with \texttt{hls4ml}~\cite{fastml_hls4ml,Duarte:2018ite,Aarrestad:2021zos,Ghielmetti:2022ndm,Schulte:2025mai} using the \texttt{VitisAccelerator}~\cite{kathail2020xilinx} backend and the streaming input/output interface. Each layer is configured with a strategy and a reuse factor (the number of multiplications performed by one multiplier per input): the first convolution, which processes every input pixel, uses the latency strategy with a reuse factor of 1, so that it keeps pace with the input stream; the second convolution uses the latency strategy with a reuse factor of 1 in Student-S and the resource strategy with a reuse factor of 4 in Student-L; and all later layers, which process at most one sixteenth as many pixels as the first, use the resource strategy with a reuse factor of 8. Layer-by-layer fixed-point precisions are chosen so that the HLS model reproduces the QKeras outputs closely: inputs are unsigned 16-bit numbers with one integer bit, weights are 16-bit numbers (seven integer bits, two for the output layer), accumulators use 24 bits for the first convolution and 32 bits for the other layers, and layer outputs use 20--28 bits with rounding and saturation. Wider accumulators than the quantized activations avoid a systematic downward bias of the output that truncation would otherwise introduce. The designs are synthesized with Vitis HLS 2023.1 at a target clock period of 5~ns and linked for the \texttt{xilinx\_u250\_gen3x16\_xdma\_4\_1} platform as a single compute unit (CU) in super logic region (SLR) 0, connected to one DDR4 bank. The depth of the internal FIFOs between the dataflow processes of the kernel wrapper is increased to 32 entries, which removes a deadlock that otherwise occurs when the kernel processes more than a few images per call. Both designs close timing at the requested kernel clock of 300~MHz. A host application, generated by \texttt{hls4ml}, transfers the input images to the card in batches of 8{,}192 images, launches the kernel, and reads back the scores.

Three versions of each Student are compared: the QKeras model executed in Python (Python Student), the bit-accurate C simulation of the HLS model (HLS C-sim), and the deployed kernel on the U250 (FPGA Student).

\subsection{Performance metrics}
\label{sec:metrics}
For a given threshold on an anomaly score, the efficiency is defined as the fraction of signal images ($\nu_e$ CC, $\nu_\mu$ CC, or $\nu_\mu$ NC) with anomaly scores above the threshold, while the cosmic-background acceptance (false-positive rate) is the fraction of cosmic test images with anomaly scores above it. The cosmic acceptance determines how much background data a trigger based on the score would retain. The mis-identification (mis-ID) rate is the fraction of cosmic images among all selected images, that is, one minus the purity. Unlike the cosmic acceptance, the mis-ID rate depends on the relative sizes of the signal and background samples, which are set here by the data-set sizes rather than by physical rates. For a random selection it equals the background fraction of the evaluation sample (0.634 for $\nu_e$ CC, 0.571 for $\nu_\mu$ CC, and 0.830 for $\nu_\mu$ NC). We report efficiency versus cosmic acceptance (equivalent to a receiver operating characteristic, ROC, curve), the area under the ROC curve (ROC AUC), the area under the efficiency--mis-ID curve, and the efficiency at fixed cosmic acceptances of 10\%, 1\%, and 0.1\%. Thresholds are set on the cosmic test set. Quoted uncertainties are binomial standard deviations on the signal efficiency and do not include the statistical uncertainty of the threshold, which becomes significant at 0.1\% acceptance (16 cosmic images).

Two non-learned observables are evaluated on the same images: the sum of all pixel values before normalization (raw ADC sum), which is a proxy for the deposited charge, and the sum of the normalized pixel values (normalized ADC sum).

\subsection{Hardware benchmarking}
\label{sec:benchmarking}
Latency and power are measured for each stage on the hardware available to us; because the platforms differ, the numbers characterize each deployment rather than providing a like-for-like comparison. The Teacher and the Python Students are run in TensorFlow~2.21 on one NVIDIA RTX PRO 4500 Blackwell GPU (32~GB, 200~W power limit) in a shared server with two AMD EPYC 9335 32-core CPUs. GPU latencies are measured after warm-up, both at batch size 1 (mean and standard deviation over 50 sequential calls, including the copy of the output back to the host) and at batch size 512 (throughput divided into a per-image time). The HLS C-sim is compiled with \texttt{g++ -O3} and run single-threaded on the same server (mean and standard deviation over 2000 calls after 200 warm-up calls); this C simulation is a bit-accurate emulation of the firmware and is not an optimized CPU implementation. Real cosmic test images are used as inputs in all cases. For the FPGA, the end-to-end time per image is the wall-clock time of the host application, including transfers between host and card, divided by the number of images processed. To separate it from the time spent reading input files, the host application loops 50 times over the 57{,}344 images (the 51{,}013 evaluation images padded to seven batches of 8192) held in host memory, processing 2{,}924{,}544 images in total. The kernel-only latency follows from the HLS cycle count and the clock frequency.

GPU board power is polled with \texttt{nvidia-smi} every 0.1~s during 20~s of sustained inference at batch size 512 and during 10~s while idle. CPU power is read every 0.2~s from the AMD Host System Management Port (HSMP) socket-power sensors, summed over both sockets, during 20~s of C-sim calls and during 10~s while idle. FPGA board power is read with \texttt{xbutil} every 0.5~s, for 10~s before the host run and throughout it; the kernel-active period is identified from the host log.

%% file: sections/results.tex
\section{Results}
\label{sec:results}

\subsection{Training and distillation}
\label{sec:resTraining}
\begin{figure}[!htbp]
    \centering
    \includegraphics[width=\textwidth]{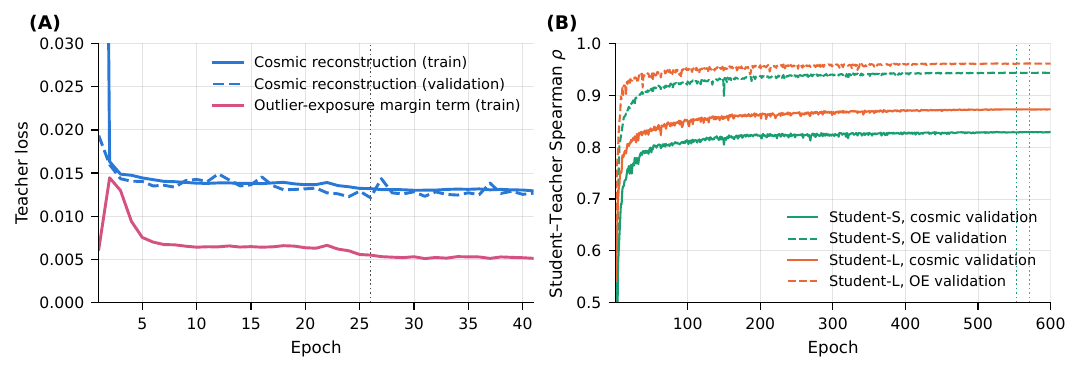}
    \caption{Training history. \textbf{(A)} Co-learning of the Teacher: cosmic reconstruction loss on the training and validation sets and the outlier-exposure margin term of Equation~\ref{eq:teacherLoss} on the OE images. The dotted line marks the epoch with the lowest Teacher validation loss, whose weights are retained. \textbf{(B)} Distillation of Student-S and Student-L from the frozen Teacher: Spearman rank correlation between Student output and Teacher target on the cosmic validation set (solid) and the OE validation set (dashed). The dotted lines mark the retained checkpoints.}
    \label{fig:training}
\end{figure}

The training history is shown in Figure~\ref{fig:training}. The Teacher validation loss reaches its minimum at outer epoch 26, and training stops at epoch 41. The cosmic reconstruction loss is similar for the training and validation sets, indicating no significant overfitting. The OE margin term decreases during the first few epochs and then stays roughly constant; for the final Teacher, 62\% of the OE images are reconstructed with an error above the margin $m$. During the distillation of the Students, the rank correlation with the Teacher rises steeply within the first 50 epochs and then continues to improve slowly as the learning rate decays. The retained checkpoints are from epochs 553 (Student-S) and 571 (Student-L), with rank correlations of 0.83 and 0.87 on the cosmic validation set and 0.94 and 0.96 on the OE validation set.

\begin{figure}[!htbp]
    \centering
    \includegraphics[width=\textwidth]{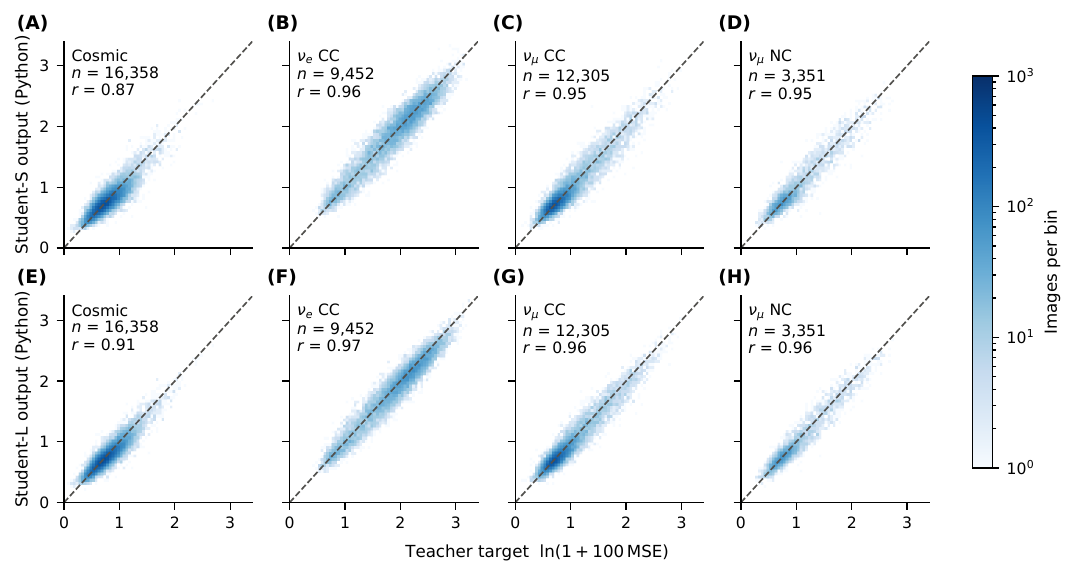}
    \caption{Python Student output versus its regression target, $\ln(1 + 100\,s_\mathrm{T})$, for \textbf{(A--D)} Student-S and \textbf{(E--H)} Student-L, for cosmic test images \textbf{(A, E)}, held-out $\nu_e$ CC images \textbf{(B, F)}, and $\nu_\mu$ CC \textbf{(C, G)} and $\nu_\mu$ NC \textbf{(D, H)} images from the inclusive BNB sample. The dashed line indicates perfect agreement; $r$ is the Pearson correlation coefficient.}
    \label{fig:correlation}
\end{figure}

Figure~\ref{fig:correlation} compares the Student outputs with their regression target for each sample. The Pearson correlation coefficient is $r=0.87$ for cosmic, 0.96 for $\nu_e$ CC, 0.95 for $\nu_\mu$ CC, and 0.95 for $\nu_\mu$ NC images for Student-S, and 0.91, 0.97, 0.96, and 0.96 for Student-L. The slopes of linear fits of Student output versus target are 0.79-0.93, so the Students reproduce the dynamic range of the Teacher score, including the high-score tail populated by $\nu_e$ CC images. The correlation is lowest for cosmic images, whose targets are concentrated in a narrow range. Repeating the training of each Student with three different random seeds gives standard deviations of at most 0.006 in $r$, 0.3 percentage points in the $\nu_e$ CC efficiency at 1\% cosmic acceptance, and 2.3 percentage points at 0.1\% acceptance; the Students shown here are those of the first seed. A more direct measure of how well the Students reproduce the Teacher's decisions is the overlap of the selected events: of the held-out $\nu_e$ CC images that the Teacher selects at a cosmic acceptance of 1\%, the FPGA implementations of Student-S and Student-L also select 96.5\% and 97.2\%, respectively, with each threshold set separately at 1\% cosmic acceptance. At 0.1\% cosmic acceptance the overlaps are 87.4\% and 90.9\%.

\subsection{Anomaly detection performance}
\label{sec:resPerformance}
\begin{figure}[!htbp]
    \centering
    \includegraphics[width=\textwidth]{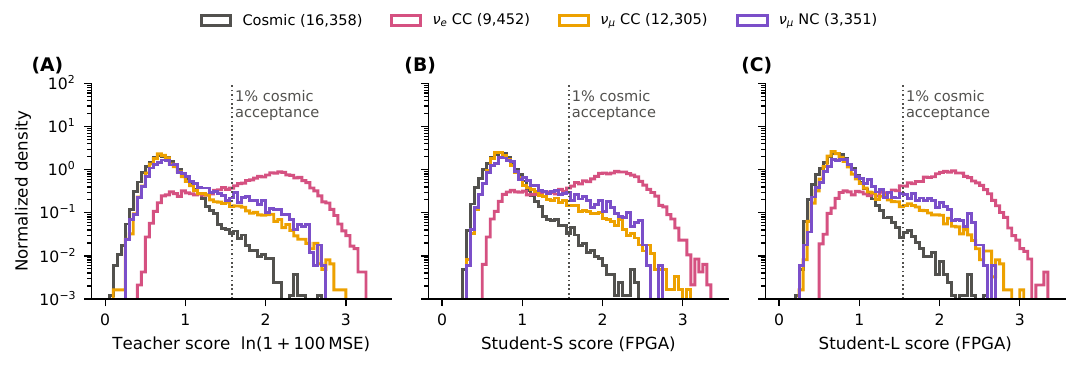}
    \caption{Normalized anomaly-score distributions for cosmic test images, held-out $\nu_e$ CC images, and $\nu_\mu$ CC and $\nu_\mu$ NC images: \textbf{(A)} Teacher score, shown as $\ln(1 + 100\,s_\mathrm{T})$, and FPGA output of \textbf{(B)} Student-S and \textbf{(C)} Student-L. The dotted lines mark the thresholds that accept 1\% of cosmic images. The numbers of images are given in parentheses.}
    \label{fig:scores}
\end{figure}

The distributions of the Teacher and FPGA Student anomaly scores are shown in Figure~\ref{fig:scores}. For all three networks, the $\nu_e$ CC distribution is shifted to much higher scores than the cosmic distribution, while the $\nu_\mu$ CC and $\nu_\mu$ NC distributions largely overlap with it and differ mainly by a longer high-score tail, which is more pronounced for $\nu_\mu$ NC.

\begin{figure}[!htbp]
    \centering
    \includegraphics[width=\textwidth]{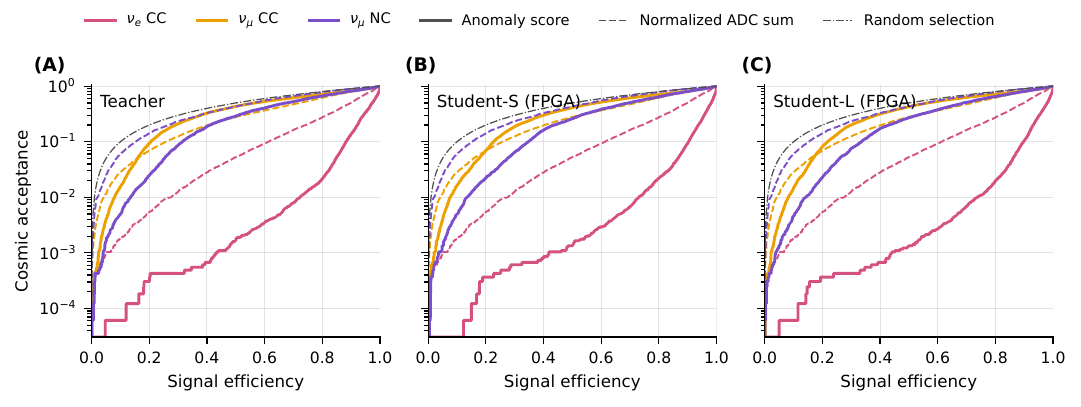}
    \caption{Selection performance against cosmic background: cosmic acceptance versus signal efficiency (ROC curve) on a logarithmic scale for \textbf{(A)} the Teacher and the FPGA implementations of \textbf{(B)} Student-S and \textbf{(C)} Student-L, for held-out $\nu_e$ CC interactions and for $\nu_\mu$ CC and $\nu_\mu$ NC interactions from the inclusive BNB sample. Solid lines show the anomaly score and dashed lines the normalized ADC sum for the same signal class; the dash-dotted line marks random selection. The Python Student curves (not shown) overlap with the FPGA curves.}
    \label{fig:performance}
\end{figure}

The resulting selection performance is shown in Figure~\ref{fig:performance} and summarized in Table~\ref{tab:performance}. For $\nu_e$ CC interactions, the Teacher reaches a ROC AUC of 0.953 and selects $72.3\pm0.5\%$ of the held-out interactions at a cosmic acceptance of 1\%, compared with $23.3\pm0.4\%$ for the raw ADC sum and $27.5\pm0.5\%$ for the normalized ADC sum traditional selection methods. The FPGA Students reach a ROC AUC of 0.962 (Student-S) and 0.959 (Student-L), with efficiencies of $73.0\pm0.5\%$ and $73.7\pm0.4\%$ at 1\% cosmic acceptance. At a cosmic acceptance of 0.1\%, the Teacher and the FPGA Students retain 43-45\% of $\nu_e$ CC interactions, compared with 1\% for the raw ADC sum. The Students thus match the Teacher at all three working points to within two percentage points; their slightly higher efficiency at 10\% cosmic acceptance, and hence ROC AUC, indicates that the distilled function is somewhat smoother than the Teacher response in the bulk of the score distribution. As a cross-check, evaluating on all 18{,}903 $\nu_e$ CC images, including the half used for OE, changes the ROC AUC by at most 0.002 and the efficiency at 1\% cosmic acceptance by at most 0.2 percentage points for the Teacher and both Students, so the networks have not memorized the OE images.

\begin{table}[!htbp]
    \centering
    \caption{Selection performance against the cosmic test set (16{,}358 images) for the held-out $\nu_e$ CC set (9{,}452 images) and the $\nu_\mu$ CC (12{,}305 images) and $\nu_\mu$ NC (3{,}351 images) interactions of the inclusive BNB sample. $\varepsilon_{x}$ denotes the signal efficiency (in \%) at a cosmic acceptance of $x$; uncertainties are binomial and do not include the uncertainty of the threshold. The area under the efficiency--mis-ID curve depends on the sample composition; for random selection it equals 0.634 ($\nu_e$ CC), 0.571 ($\nu_\mu$ CC), and 0.830 ($\nu_\mu$ NC).}
    \label{tab:performance}
    \small
    \setlength{\tabcolsep}{3pt}
    \begin{tabular}{llccrrr}
        \toprule
        Signal & Score & ROC AUC & Eff.--mis-ID AUC & $\varepsilon_{10\%}$ & $\varepsilon_{1\%}$ & $\varepsilon_{0.1\%}$ \\
        \midrule
        \multirow{7}{*}{$\nu_e$ CC}
          & Raw ADC sum        & 0.834 & 0.232 & $58.1\pm0.5$ & $23.3\pm0.4$ & $1.0\pm0.1$ \\
          & Normalized ADC sum & 0.842 & 0.210 & $61.2\pm0.5$ & $27.5\pm0.5$ & $5.8\pm0.2$ \\
          & Teacher            & 0.953 & 0.055 & $88.3\pm0.3$ & $72.3\pm0.5$ & $43.6\pm0.5$ \\
          & Student-S, Python  & 0.962 & 0.048 & $90.3\pm0.3$ & $73.1\pm0.5$ & $43.4\pm0.5$ \\
          & Student-S, FPGA    & 0.962 & 0.048 & $90.3\pm0.3$ & $73.0\pm0.5$ & $43.4\pm0.5$ \\
          & Student-L, Python  & 0.959 & 0.049 & $89.8\pm0.3$ & $73.7\pm0.4$ & $44.3\pm0.5$ \\
          & Student-L, FPGA    & 0.959 & 0.049 & $89.7\pm0.3$ & $73.7\pm0.4$ & $44.5\pm0.5$ \\
        \midrule
        \multirow{7}{*}{$\nu_\mu$ CC}
          & Raw ADC sum        & 0.586 & 0.490 & $18.1\pm0.3$ & $2.4\pm0.1$ & $0.1\pm0.0$ \\
          & Normalized ADC sum & 0.655 & 0.413 & $25.7\pm0.4$ & $4.4\pm0.2$ & $0.4\pm0.1$ \\
          & Teacher            & 0.575 & 0.457 & $20.5\pm0.4$ & $8.0\pm0.2$ & $2.5\pm0.1$ \\
          & Student-S, Python  & 0.588 & 0.443 & $22.6\pm0.4$ & $7.7\pm0.2$ & $2.2\pm0.1$ \\
          & Student-S, FPGA    & 0.589 & 0.443 & $22.6\pm0.4$ & $7.7\pm0.2$ & $2.2\pm0.1$ \\
          & Student-L, Python  & 0.579 & 0.450 & $21.8\pm0.4$ & $8.1\pm0.2$ & $2.3\pm0.1$ \\
          & Student-L, FPGA    & 0.579 & 0.450 & $21.7\pm0.4$ & $8.2\pm0.2$ & $2.3\pm0.1$ \\
        \midrule
        \multirow{7}{*}{$\nu_\mu$ NC}
          & Raw ADC sum        & 0.521 & 0.814 & $13.6\pm0.6$ & $1.6\pm0.2$ & $0.1\pm0.1$ \\
          & Normalized ADC sum & 0.542 & 0.797 & $15.2\pm0.6$ & $2.0\pm0.2$ & $0.2\pm0.1$ \\
          & Teacher            & 0.651 & 0.624 & $31.4\pm0.8$ & $13.5\pm0.6$ & $4.1\pm0.3$ \\
          & Student-S, Python  & 0.667 & 0.604 & $34.7\pm0.8$ & $13.5\pm0.6$ & $4.1\pm0.3$ \\
          & Student-S, FPGA    & 0.667 & 0.604 & $34.8\pm0.8$ & $13.5\pm0.6$ & $4.1\pm0.3$ \\
          & Student-L, Python  & 0.664 & 0.609 & $33.5\pm0.8$ & $14.1\pm0.6$ & $3.9\pm0.3$ \\
          & Student-L, FPGA    & 0.664 & 0.610 & $33.5\pm0.8$ & $14.1\pm0.6$ & $3.9\pm0.3$ \\
        \bottomrule
    \end{tabular}
\end{table}

For $\nu_\mu$ CC interactions, all scores perform only slightly better than random selection: the ROC AUC is 0.58--0.59 for the Teacher and both Students and 0.66 for the normalized ADC sum. At 1\% cosmic acceptance, the Teacher selects $8.0\pm0.2\%$ of $\nu_\mu$ CC interactions and the FPGA Students $7.7\pm0.2\%$ and $8.2\pm0.2\%$, compared with $4.4\pm0.2\%$ for the normalized ADC sum. This is expected, since the muon tracks of $\nu_\mu$ CC interactions resemble the cosmic-ray training images; the normalized ADC sum, which exploits the larger charge of the interactions, is better only at loose working points. The $\nu_\mu$ NC interactions, which have no muon, are separated better: the ROC AUC is 0.65 for the Teacher and 0.66--0.67 for the Students, and at 1\% cosmic acceptance the Teacher and the FPGA Student-S select $13.5\pm0.6\%$ and the FPGA Student-L $14.1\pm0.6\%$, whereas the raw and normalized ADC sums are close to random (ROC AUC 0.52--0.54, at most 2\% selected). The anomaly scores thus respond to the topology of $\nu_\mu$ NC interactions, which are absent from the OE sample, although with an efficiency far below that for $\nu_e$ CC interactions.

\begin{figure}[!htbp]
    \centering
    \includegraphics[width=\textwidth]{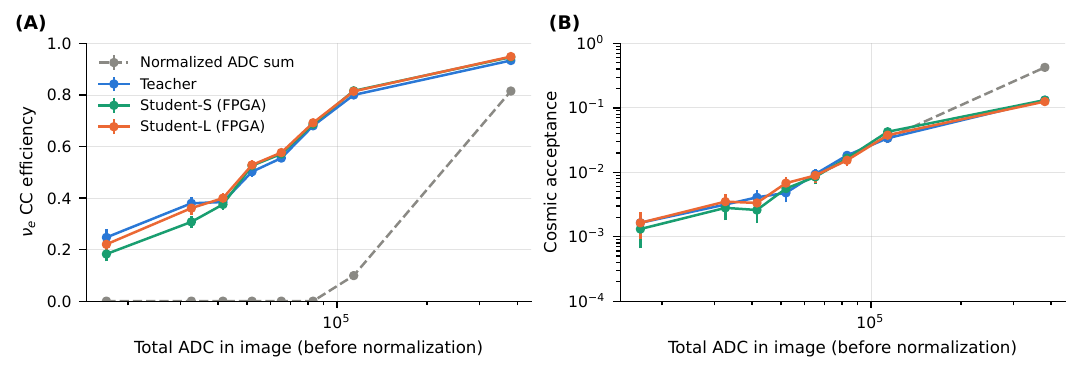}
    \caption{Dependence of the selection on deposited charge. \textbf{(A)} Held-out $\nu_e$ CC efficiency and \textbf{(B)} cosmic acceptance in intervals of the raw ADC sum of the image, for score thresholds that give a cosmic acceptance of 1\% over the full cosmic test set. Intervals contain equal numbers of cosmic and $\nu_e$ CC images combined. Error bars are binomial; intervals without selected cosmic images are not shown in \textbf{(B)}.}
    \label{fig:charge}
\end{figure}

Because the $\nu_e$ CC images contain more charge than the cosmic images (median raw ADC sum of $1.0\times10^5$ compared with $4.5\times10^4$), part of the separation in Figure~\ref{fig:performance} is calorimetric. Figure~\ref{fig:charge} disentangles the two by showing the efficiency and the cosmic acceptance in intervals of raw ADC sum, using the threshold that yields 1\% cosmic acceptance overall. The normalized ADC sum selects only images in the two highest-charge intervals. The Teacher retains a $\nu_e$ CC efficiency of 25-38\% even in the three lowest-charge intervals, where its cosmic acceptance is below 0.5\%, showing that it responds to the event topology and not only to the amount of charge. The FPGA Students follow the Teacher closely across the full charge range: in the three lowest-charge intervals they select 18-38\% (Student-S) and 22-40\% (Student-L) of $\nu_e$ CC interactions, and their cosmic acceptance rises with charge in the same way as that of the Teacher, reaching 13\% (Student-S) and 12.5\% (Student-L) in the highest-charge interval, compared with 13\% for the Teacher. The distilled Students therefore preserve both the calorimetric and the topological components of the Teacher response; the small remaining loss is concentrated in the two lowest-charge intervals and is larger for the narrower Student-S.

\subsection{Agreement between software and firmware}
\label{sec:resAgreement}
\begin{figure}[!htbp]
    \centering
    \includegraphics[width=\textwidth]{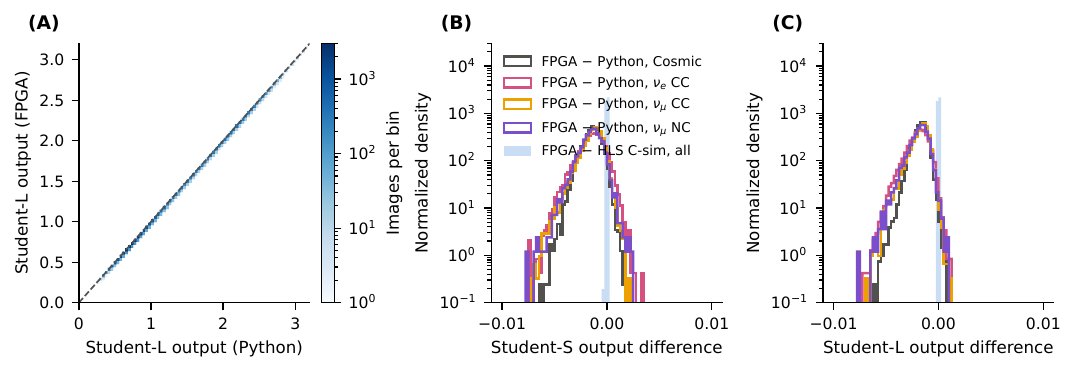}
    \caption{Agreement between software and firmware implementations of the Students. \textbf{(A)} FPGA output versus Python output of Student-L for all evaluation images; the dashed line indicates perfect agreement. \textbf{(B, C)} Distribution of the output difference between the FPGA and Python implementations for each sample, and between the FPGA implementation and the HLS C simulation for all evaluation images, for \textbf{(B)} Student-S and \textbf{(C)} Student-L.}
    \label{fig:hls}
\end{figure}

Figure~\ref{fig:hls} compares the outputs of the Python Students, the HLS C-sim, and the FPGA Students. The FPGA Students and the HLS C-sim agree to within $3.2\times10^{-4}$ (Student-S) and $1.8\times10^{-4}$ (Student-L) for all 51{,}013 evaluation images, confirming that the deployed firmware behaves as simulated. Relative to the Python Students, the FPGA outputs are lower by 0.0014 (Student-S) and 0.0017--0.0020 (Student-L) on average, with a maximum absolute difference of 0.0076 and a correlation coefficient of at least 0.99999. The small offset arises from the fixed-point representation of the weights and intermediate results; the wide accumulators and the rounding of layer outputs (Section~\ref{sec:fpga}) keep it two orders of magnitude below the spread of the Student outputs. Accordingly, the ROC AUC and the efficiencies at fixed cosmic acceptance of the FPGA and Python Students agree to within 0.0002 and 0.3 percentage points, respectively (Table~\ref{tab:performance}). In deployment, thresholds would be calibrated on the FPGA output itself.

\subsection{Resource utilization, latency, and power}
\label{sec:resResources}
The model sizes are listed in Table~\ref{tab:model_sizes}. Distillation reduces the parameter count from 59{,}375 to 1{,}614 (Student-S) and 3{,}530 (Student-L)---factors of 37 and 17, respectively---and the weight storage from 232~KiB in 32-bit floating point to 3.0 and 6.7~KiB in fixed point.

\begin{table}[!htbp]
    \centering
    \caption{Model sizes. The weight size is the raw storage of all parameters: 32-bit floating point for the Teacher and the Python Students, and the fixed-point widths of the firmware for the HLS Students, in which the batch normalization of the first dense layer is folded into its weights.}
    \label{tab:model_sizes}
    \begin{tabular}{lrr}
        \toprule
        Model & Parameters & Weight size [KiB] \\
        \midrule
        Teacher                   & 59{,}375 & 232 \\
        Student-S, Python (QKeras)    & 1{,}614 &  6.3 \\
        Student-S, HLS (fixed point)  & 1{,}614 &  3.0 \\
        Student-L, Python (QKeras)    & 3{,}530 & 13.8 \\
        Student-L, HLS (fixed point)  & 3{,}530 &  6.7 \\
        \bottomrule
    \end{tabular}
\end{table}

The FPGA resource utilization is given in Table~\ref{tab:utilization}. After implementation, Student-S uses 348 DSP slices (11\% of one SLR), 27{,}332 LUTs (6\%), 32{,}711 flip-flops (4\%), and 108 18-kb block RAMs (8\%); Student-L uses 527 DSP slices (17\%), 36{,}451 LUTs (8\%), 44{,}367 flip-flops (5\%), and 150 block RAMs (11\%). The HLS synthesis estimates agree for the DSP slices but are 1.4-2.5 times higher than the post-route values for BRAM, FFs and LUTs, as HLS estimates are known to be conservative. DSP slices are the limiting resource. Ignoring the platform shell and routing constraints, eight Compute Units (CUs) of Student-S or five of Student-L would fit in one SLR by DSP count (six and four using the more conservative HLS LUT estimates), that is, about 24-32 and 16-20 CUs in the four SLRs of the U250.

\begin{table}[!htbp]
    \centering
    \caption{Resource utilization of the Student kernels on the Xilinx Alveo U250 (one compute unit each). Post-route values are taken from the Vivado utilization report of the kernel after implementation; HLS values are the Vitis HLS 2023.1 synthesis estimates. Percentages are given with respect to one of the four super logic regions (SLRs) of the device (1{,}344 BRAM18, i.e.\ 672 BRAM36, 3{,}072 DSP, 864{,}000 FF, 432{,}000 LUT and 320 URAM). The platform shell, which is not included, occupies a further 101{,}201 LUTs, 164{,}577 FFs, 166 BRAM36 and 7 DSPs. BRAM: block RAM, counted in 18-kb units; DSP: digital signal processing slice; FF: flip-flop; LUT: look-up table; URAM: UltraRAM.}
    \label{tab:utilization}
    \begin{tabular}{lrrrr}
        \toprule
        & \multicolumn{2}{c}{Student-S} & \multicolumn{2}{c}{Student-L} \\
        \cmidrule(lr){2-3} \cmidrule(lr){4-5}
        Resource & Post-route (\%) & HLS (\%) & Post-route (\%) & HLS (\%) \\
        \midrule
        BRAM (18 kb) &       108 (8) &       151 (11) &       150 (11) &       211 (16) \\
        DSP          &      348 (11) &       350 (11) &       527 (17) &       527 (17) \\
        FF           & 32{,}711 (4) &  54{,}896 (6) &  44{,}367 (5) &  85{,}507 (10) \\
        LUT          & 27{,}332 (6) &  67{,}047 (16) &  36{,}451 (8) &  90{,}057 (21) \\
        URAM         &         4 (1) &          0 (0) &          6 (2) &          0 (0) \\
        \bottomrule
    \end{tabular}
\end{table}

The per-image processing times are listed in Table~\ref{tab:latencies}. The HLS schedules of both Students have a latency of 13{,}081 clock cycles and an initiation interval of 13{,}071-13{,}072 cycles per image, which correspond to 43.6~\textmu s at the 300~MHz kernel clock. The interval is set by streaming the zero-padded $66\times66$ input through the first convolution at about three cycles per pixel and is therefore the same for both widths. When the host application processes 2{,}924{,}544 images held in memory, the measured end-to-end throughput is 21{,}657 (Student-S) and 21{,}643 (Student-L) images per second, or 46.2~\textmu s per image. Transfers and host overhead therefore add only about 2.6~\textmu s per image (6\%) in batched operation. A single pass over the 57{,}344 evaluation images gives 47.4 and 49.6~\textmu s per image, which reflects run-to-run variations of the host overhead for short runs. With 20 CUs operating in parallel, the kernel interval would correspond to about 2.2~\textmu s per image, provided the input data (8~KiB per image) can be supplied at the corresponding rate of about 3.8~GB/s. On the GPU, the per-image time at batch size 1 is dominated by framework overhead: 3.5~ms for the Teacher and 9.6-9.7~ms for the Python Students, whose quantized layers are emulated with additional floating-point operations. At batch size 512, the per-image times drop to 11.1~\textmu s for the Teacher and 23.7 and 27.5~\textmu s for Student-S and Student-L. The bit-accurate HLS C-sim requires 6.4 and 11.0~ms per image on a single CPU core, roughly in proportion to the 0.5 and 1.1 million multiply-accumulate operations per image of the two Students.

\begin{table}[!htbp]
    \centering
    \caption{Per-image processing time for each model and platform. GPU values are given at batch size 1 (mean $\pm$ standard deviation over 50 calls) and as the per-image time at batch size 512. The CPU values are for the bit-accurate HLS C simulation, run single-threaded (mean $\pm$ standard deviation over 2000 calls). For the FPGA, the kernel latency and initiation interval follow from the HLS cycle counts at the 300~MHz kernel clock, and the end-to-end value is the host wall-clock time per image for batches of 8192 images held in host memory, including host--card transfers (Section~\ref{sec:benchmarking}).}
    \label{tab:latencies}
    \begin{tabular}{llrr}
        \toprule
        \multirow{2}{*}{Model} & \multirow{2}{*}{Platform} & \multicolumn{2}{c}{Time per image [\textmu s]} \\
        & & Single image & Batched \\
        \midrule
        Teacher                  & GPU (NVIDIA RTX PRO 4500)  & $3{,}483 \pm 16$   & 11.1 \\
        Student-S, Python        & GPU (NVIDIA RTX PRO 4500)  & $9{,}614 \pm 22$   & 23.7 \\
        Student-L, Python        & GPU (NVIDIA RTX PRO 4500)  & $9{,}657 \pm 281$  & 27.5 \\
        Student-S, HLS C-sim     & CPU (AMD EPYC 9335)        & $6{,}381 \pm 67$   & -- \\
        Student-L, HLS C-sim     & CPU (AMD EPYC 9335)        & $11{,}002 \pm 28$  & -- \\
        Student-S/L, kernel      & FPGA (Xilinx Alveo U250)   & 43.6               & 43.6 \\
        Student-S, end to end    & FPGA (Xilinx Alveo U250)   & --                 & 46.2 \\
        Student-L, end to end    & FPGA (Xilinx Alveo U250)   & --                 & 46.2 \\
        \bottomrule
    \end{tabular}
\end{table}

The measured power is summarized in Table~\ref{tab:power}. On the GPU, sustained batched inference raises the board power from 34~W when idle to 155~W for the Teacher and to 75 and 85~W for Student-S and Student-L, which corresponds to 1.7, 1.8, and 2.3~mJ per image at batch size 512. Running the single-threaded HLS C-sim increases the CPU package power of the two sockets from $153\pm10$~W to 199~W; because the server is shared, the idle power fluctuates by about 10~W, and the increase should be regarded as indicative. The FPGA board power averaged over the 135~s in which the kernel was processing images is 26.4~W for Student-S and 26.8~W for Student-L, 0.5 and 0.6~W above the idle value measured before each run. Since the board power drifts by a few tenths of a watt over the 400~s host run (during which input files are read and outputs written), the dynamic power of the kernel is at most about 0.5~W. The total board power corresponds to 1.2~mJ per image at the measured end-to-end rate, dominated by the static consumption of the card; the kernel's dynamic contribution is at most about 25~\textmu J per image.

\begin{table}[!htbp]
    \centering
    \caption{Power consumption during inference, given as the mean (standard deviation) of the samples. GPU power is the board power from \texttt{nvidia-smi} during sustained inference at batch size 512. CPU power is the package power of both sockets from the AMD HSMP interface while the single-threaded HLS C-sim runs; the idle CPU power fluctuates because the machine is shared (see text). FPGA power is the board power from \texttt{xbutil}; the active value is averaged over the period in which the kernel was processing images.}
    \label{tab:power}
    \small
    \setlength{\tabcolsep}{4pt}
    \begin{tabular}{llrrr}
        \toprule
        Platform & Model & Idle [W] & Active [W] & Difference [W] \\
        \midrule
        \multirow{3}{*}{\shortstack[l]{GPU\\(NVIDIA RTX PRO 4500)}} & Teacher              & 34.4 (0.2) & 155.1 (15.7) & $+121$ \\
                                   & Student-S, Python    & 34.4 (0.2) &  74.5 (2.0)  & $+40$ \\
                                   & Student-L, Python    & 34.4 (0.2) &  85.1 (3.6)  & $+51$ \\
        \midrule
        \multirow{2}{*}{\shortstack[l]{CPU\\(AMD EPYC 9335)}} & Student-S, HLS C-sim & 152.6 (9.6) & 198.7 (0.5) & $+46$ \\
                                   & Student-L, HLS C-sim & 152.6 (9.6) & 198.7 (0.4) & $+46$ \\
        \midrule
        \multirow{2}{*}{\shortstack[l]{FPGA\\(Xilinx Alveo U250)}} & Student-S & 25.96 (0.09) & 26.42 (0.16) & $+0.46$ \\
                                   & Student-L            & 26.22 (0.07) & 26.80 (0.15) & $+0.58$ \\
        \bottomrule
    \end{tabular}
\end{table}

%% file: sections/discussion.tex
\section{Discussion}
\label{sec:discussion}
We have presented FIREFLY, an end-to-end framework for real-time anomaly detection in LArTPCs. It covers the full chain from publicly available LArTPC detector data to an FPGA kernel implementation: a Teacher autoencoder trained on real cosmic-ray data with outlier exposure, knowledge distillation into quantized Students of 1{,}614 and 3{,}530 parameters, and conversion with \texttt{hls4ml} into firmware running on an Alveo U250 accelerator card. We have also demonstrated an application of FIREFLY to the detection of rare $\nu_e$ CC interactions in MicroBooNE---a surface-operated LArTPC subject to ambient cosmic-ray background and two orders of magnitude more abundant $\nu_\mu$ interactions. Trained only on cosmic images and a small OE sample, the Teacher selects 72\% of held-out $\nu_e$ CC interactions at 1\% cosmic acceptance, about three times the efficiency of a traditional selection based on the total charge. The FPGA Students select 73-74\% at the same acceptance while using at most 17\% of the DSP slices of one SLR, and their outputs agree with the bit-accurate simulation and with the software models.

The results also show where performance can be lost and how to avoid it. Converting the Students to firmware costs almost nothing: with sufficiently wide accumulators the fixed-point offset is below 0.008 and does not change the selection. Both Students reproduce the Teacher target closely, with $r=0.87$-0.96 for Student-S and 0.91-0.97 for Student-L (Figure~\ref{fig:correlation}). The wider Student-L improves the correlation mainly for cosmic images, whose targets are concentrated in a narrow range, while the two Students perform alike for neutrino interactions. Because their first convolution operates at the full input resolution, the Students can resolve the fine-grained structure that distinguishes electromagnetic showers from tracks; a streaming FPGA implementation provides this at little cost, and a Student whose decisions largely coincide with those of the Teacher fits in a small fraction of the target FPGA. We note two important technical points: the weights of the first dense layer, into which batch normalization is folded, must not be quantized with too few integer bits, which would clip them; and checkpoints should be selected on a validation set that includes anomalous images, since the cosmic validation loss alone does not constrain the high-score tail. Further gains in performance may come from sparse convolutions~\cite{tsoi2025sparsepixelsefficientconvolutionsparse}, which would allow larger networks at the same cost, and from a Teacher that is itself more sensitive to signals unlike its OE sample.

In terms of throughput performance, the processing rate is compatible with continuous, real-time operation. Assuming the same preprocessing, a MicroBooNE collection-plane readout of 3.2~ms would have had to be segmented into 35 windows of the size used here ($5\times7$, with padding at the edges), which a single CU processes in about 1.5~ms. The DUNE horizontal drift far detector will be organized into roughly MicroBooNE-sized anode plane assemblies (APAs), with each APA including 960 collection wires. Each APA would thus yield ten windows per 3.2~ms of data, processed in about 0.4~ms. These estimates neglect the cost of overlapping windows, data movement, and preprocessing in firmware, but they indicate that the network itself does not limit the throughput, and that the multi-CU scaling in Section~\ref{sec:resResources} leaves substantial margin.

Several limitations of this study must be addressed before in situ deployment. First, the signal window is placed using simulation truth so that it contains as much of the neutrino interaction as possible. In an actual implementation within a streaming data acquisition system, the full readout must be tiled without this knowledge, and interactions split across window boundaries will be selected less efficiently. Performance might be improved through retraining; alternatively, overlapping tiles reduce this effect at the cost of more inferences. Second, the $\nu_e$ CC sample is used both for OE and, after the split, for evaluation. Although the held-out images are never seen during training, the performance quoted for $\nu_e$ CC interactions is therefore not a test of model independence. The weak response to $\nu_\mu$ CC interactions shows the limits of the method for signals that resemble the training background, and the somewhat stronger response to $\nu_\mu$ NC interactions is a first indication of sensitivity to topologies outside the OE sample. A stronger test requires larger samples of anomalies of different topology that are absent from the OE sample, such as dedicated rare meson decays, or simulated beyond-Standard Model interactions, and a comparison with a model trained without OE. Third, while the background images are real data, the neutrino interactions are simulated, so differences between data and simulation may affect the signal efficiency. (The cosmic acceptance, which sets the data rate, is measured directly on data.) Fourth, the coarse pooling ($24\times8$ ticks and wires per pixel) and the 50-ADC pixel threshold suit GeV-scale neutrino beam interactions but would suppress the MeV-scale signals of supernova neutrinos and other low-energy physics, which would require a dedicated configuration. Finally, the FPGA results are for a single CU; multi-CU scaling is projected rather than measured, and the board power measurement only bounds the dynamic power of the kernel at about 0.5~W. A sustained streaming test with several CUs would establish both the achievable throughput and the energy per inference.

Taken together, these results show that knowledge-distilled anomaly detection can be effectively and efficiently deployed on FPGAs at the scale of image data generated by currently operating LArTPC experiments. The presented end-to-end framework---FIREFLY---serves a platform for the development of such LArTPC data selection and/or filtering applications that do not rely on a specific signal model, facilitates further development towards real-time implementations, and enables further demonstration on real data and/or during experimental operations. 

More broadly, FIREFLY can be used for the development and benchmarking of real-time anomaly detection on a variety of particle-imaging detector data, and we provide user instructions in the appendix and a dedicated online software repository.

%% file: sections/appendix.tex
\appendix
\renewcommand{\thesection}{\Alph{section}}
\renewcommand{\theHsection}{app.\Alph{section}}

\section{Details of the FIREFLY pipeline}
\label{app:pipeline}
This appendix describes the stages of the pipeline in Figure~\ref{fig:pipeline} in general terms. For each stage it gives the input and the output, what is common to all applications, and what has to be chosen for a new one. Only anomaly detection on LArTPC images is demonstrated in this work; statements about other tasks describe what the pipeline is designed to accommodate and have not been tested. A guide to each stage, together with a small example that runs on toy images, is provided at \url{https://github.com/NevisRAD/FIREFLY}.

\subsection{Data and task}
\label{app:data}
This stage is specific to the application. Its output is a set of fixed-size, two-dimensional images, normalized to a common range and split into training, validation, and test sets. For anomaly detection, the training images are a sample of nominal detector activity, optionally complemented by a small labeled sample of outliers for OE; for classification, they are labeled by class. The image size is the main choice that affects the later stages, because the streaming firmware reads the image pixel by pixel and its latency grows with the number of pixels (about three clock cycles per pixel in the designs of this work). The detector readout therefore has to be windowed and pooled to an image size that meets the latency requirement while keeping the features that distinguish the signals of interest. The choices made in this work are described in Sections~\ref{sec:data} and~\ref{sec:preprocessing}.

\subsection{Large network (Teacher)}
\label{app:teacher}
This stage is also specific to the application. The Teacher runs only offline, in floating point, and is not constrained by the target hardware, so its architecture can be chosen freely for the data and the task, for example a convolutional network, an autoencoder, or a transformer. The only requirement of the later stages is that the Teacher assigns to every image the quantity on which the selection is based: a single score for anomaly detection, or a set of class probabilities for classification. In this work, the Teacher is a convolutional autoencoder trained with OE, and its output is the reconstruction error of Equation~\ref{eq:teacherScore} (Sections~\ref{sec:networks} and~\ref{sec:training}).

\subsection{Knowledge distillation}
\label{app:distillation}
The distillation procedure is common to all applications. The trained Teacher is frozen, and the Student is trained to reproduce the Teacher output directly from the input image. The training images are augmented on the fly, and the Teacher is evaluated on the augmented images to provide their targets, so that the Student learns the Teacher function rather than a fixed set of labels. After each epoch, the agreement between Student and Teacher is measured on validation images that include anomalous examples, and the checkpoint with the best agreement is retained. The settings of the procedure depend on the application and have to be tuned: the transformation applied to the Teacher output to form the target, the weighting of the loss, the composition of the batches, the augmentations that are valid for the detector, and the learning-rate schedule. The settings used in this work are given in Section~\ref{sec:training}.

\subsection{Small network (Student)}
\label{app:student}
The Student follows a common template: a quantized convolutional network, trained with quantization-aware training in QKeras, in which a small number of convolution and pooling stages reduce the image to a few features, followed by global pooling and dense layers. The first convolution operates at the full input resolution, and the size of the network is set by a single width multiplier applied to the numbers of filters and dense units, which gives a direct handle on the trade-off between FPGA resources and fidelity to the Teacher. Only the output layer depends on the task: a single non-negative output for an anomaly score, or one output per class for classification. The fixed-point precision of weights and activations is chosen together with the firmware settings of the next stage. The two Students of this work are described in Section~\ref{sec:networks} and Table~\ref{tab:architecture}.

\subsection{Firmware generation and deployment}
\label{app:firmware}
This stage does not depend on the application. The trained Student is converted to HLS code with \texttt{hls4ml}, with a strategy, a reuse factor, and fixed-point precisions assigned to each layer. Before synthesis, the bit-accurate C simulation of the HLS model is compared with the QKeras model on real images, and the precisions are adjusted until the outputs agree. The design is then synthesized, linked for the target platform, and run from a host application that transfers the images to the card and reads back the outputs. Moving to a different FPGA or accelerator card changes the backend and platform settings of this stage but not the earlier ones. The configuration used for the Alveo U250 is given in Section~\ref{sec:fpga}.

\subsection{Benchmarking}
\label{app:benchmarking}
The benchmarks are common to all applications and cover three aspects. The first is task performance. The same held-out images are processed by the Teacher, the Student in software, the HLS C simulation, and the Student on the FPGA, which separates what is lost in distillation from what is lost in the conversion to fixed-point firmware; simple non-learned selections on the same images serve as a baseline. The second is resource usage, taken after implementation and expressed relative to the part of the device available to the design. The third is latency, both of the kernel alone and end to end including transfers between host and card, together with the power drawn at each stage. The metrics and measurement procedures of this work are defined in Sections~\ref{sec:metrics} and~\ref{sec:benchmarking}.